%% file: main.tex
\documentclass[letterpaper,10pt]{article}

\usepackage{tikz}
\usepackage[top=1in,bottom=1in,left=0.75in,right=0.75in]{geometry}
\usepackage{amsmath}
\usepackage{xspace}
\usepackage{enumitem}
\usepackage{booktabs}
\usepackage{multirow}
\usepackage{url}

\usepackage{filecontents}

\newcommand{\sys}{SwiftReboot\xspace}

\begin{document}

\date{}

\title{\sys: Fast LLM Inference Engine Restart through Fine-Grained Resource Reuse}

\author{Yichen Wang, Yuetao Jiang, Bin Liang, Zijie Zhou, Hao Yin, and Junping Zhao\thanks{Corresponding author: \texttt{zhaojp@siflow.cn}}\\[1ex] Rank Computing\\[1ex] \url{https://siflow.cn/}}

\maketitle

\input{tex/00_abstract_rewrited}

\input{tex/01_introduction_rewrited}

\input{tex/02_background}

\input{tex/03_overview}

\input{tex/04_state}

\input{tex/05_execution}

\input{tex/06_client}

\input{tex/07_implementation}

\input{tex/08_evaluation}

\input{tex/09_related}

\input{tex/10_discussion}

\input{tex/11_conclusion}

\bibliographystyle{plain}
\bibliography{ref}

\end{document}

%% file: tex/00_abstract_rewrited.tex
\begin{abstract}
Restarting a large language model (LLM) serving engine has become a routine
part of operating a production service. Engines must restart for model
upgrades and for failure recovery, and emerging workflows such as recursive
self-improvement make restarts far more frequent, because these workflows
repeatedly tune settings that are fixed at engine startup, including KV cache
capacity and the attention backend. Each restart repeats most of the
initialization work that the previous start already performed, so
initialization has become a recurring bottleneck rather than a one-time cost.
Existing techniques either accelerate individual initialization steps or
reuse resources within a fixed configuration or for a single component.
These approaches share one architectural limitation: in today's engines,
resources are bound to the lifetime of the engine process, even when a
reconfiguration invalidates only a subset of them.

We present \sys, a system for fast and flexible LLM serving engine restarts
through \emph{fine-grained resource reuse}. \sys virtualizes the interfaces
through which an engine reaches its resources and externalizes resource
ownership, so that resources can outlive individual engine processes and
remain available to later engine instances. It manages resources
independently according to the configuration attributes each one depends on,
which lets it selectively reuse, repair, or rebuild them under
reconfiguration. Layered residency preserves data and live execution
resources, reuses compilation and tuning results, and keeps memory layout and
placement intact where possible. A pre-initialized standby process further
reduces host-side overhead during restart.

We implement \sys and integrate it with SGLang. Extensive experiments on modern LLMs show that \sys achieves up to 7.1--8.3$\times$ restart speedup
and returns the first token 6.8--8.3$\times$ sooner under reconfiguration than
the best baseline, without compromising serving performance and correctness.
\end{abstract}

%% file: tex/01_introduction_rewrited.tex
\section{Introduction}
\label{sec:introduction}

Restarting a large language model (LLM) serving engine is now routine.
Engines restart when models are upgraded and when failures occur, and
emerging workflows such as recursive self-improvement (RSI) restart them far
more often. RSI repeatedly tunes settings that are fixed at startup,
including KV cache capacity and the attention backend, and each tuning step
requires a fresh engine instance with the new configuration. Each restart is
expensive. On our production LLM serving platform, which runs on more than
1,000 GPUs, restarting the workers that serve a 284B-parameter model takes
113.9 seconds on average. In rapid tuning loops such as RSI, that cost
accumulates over many iterations and becomes a dominant bottleneck in the
optimization loop.

A breakdown of engine restarts in \S\ref{sec:bg-anatomy} shows that much of
this time goes to work the previous engine start already performed. We
separate an LLM engine into three planes. The \textbf{host plane} performs
host-side initialization, such as framework imports and worker process
creation. The \textbf{state plane} holds model data, such as weights and
engram tables, together with state accumulated during serving, such as the
key-value (KV) cache and the n-gram corpus used for speculative decoding.
The \textbf{execution plane} consists of GPU runtime resources, such as
loaded modules, CUDA graphs, and NCCL communicators. Resources in these
planes differ in what they depend on and how long they live. Some remain
valid across a configuration change, while others must be rebuilt, which
leaves room to carry the valid ones across restarts instead of
reconstructing everything.

Keeping these resources across restarts is natural in principle, but
existing systems struggle to do it under reconfiguration. One line of work
accelerates initialization by overlapping independent
tasks~\cite{IgniteServe,InstantInfer} or by optimizing individual steps such
as weight loading~\cite{InstantTensor,flashboot}. These methods shorten some
phases, but they still repeat most of the same work at every restart, which
caps the attainable speedup. A more fundamental line eliminates repeated
work through checkpoint-and-restore~\cite{Singularity,Dynamo,warmctl} or
component-level reuse~\cite{Anchor,Dynamo,Foundry,Medusa}. The gains are
real, but the reuse is either configuration-specific, so it is lost as soon
as the new engine has no compatible snapshot, or component-specific, so it
eliminates initialization only for selected resources. Keeping model
weights, for example, does nothing for the cost of reconstructing CUDA
graphs and other runtime resources, and those costs remain on the restart
path.

The underlying problem is tight coupling. Most resources in today's LLM
engines are bound to the lifetime of the engine process, even though they
depend on different parts of the configuration. Reducing the maximum batch
size for CUDA graph capture from 16 to 8, for instance, makes only the
graphs for larger batches unnecessary; the remaining graphs and other
runtime resources stay valid and could be reused as they are. Conversely,
updating model weights, even without changing their layout, invalidates
every KV entry computed with the old weights. Our key insight is that the
granularity of reuse should follow these dependencies rather than process
boundaries. Decoupling resource lifetimes from the engine process then
enables what we call \textbf{fine-grained resource reuse} across
reconfigurations.

Realizing this architecture raises two challenges. First, resources within
and across the three planes have tangled dependencies. Relocating a single
shared buffer, for example, can make an entire family of CUDA graphs unsafe
to replay, and a missed dependency can make a reused object unsafe as well.
The task is therefore to disentangle resource lifetimes and, equally, to
track their dependencies and compose reused and newly created resources
safely. Second, redesigning the engine around this architecture would also
mean reimplementing the optimizations that mainstream engines such as
SGLang~\cite{SGLang} and vLLM~\cite{vLLM} already provide. A practical
solution has to deliver fine-grained reuse without replacing the existing
runtime.

We present \sys, a system for fast and flexible LLM engine restarts. \sys
decouples resource ownership from the engine process through a client-server
architecture. Its key insight is that an engine's view of its resources can
be separated from who actually owns them. Existing engines reach resources
through well-defined programming interfaces, such as CUDA and NCCL on the
GPU and the C++ Standard Library on the CPU. By virtualizing these
interfaces and externalizing the management of persistent state, \sys lets
the engine operate as if it owns its resources, while a residency server
manages them independently of the client process. From the engine's
perspective, little has changed; from the server's perspective, resources
are long-lived objects that can be checked, repaired, and handed to the next
engine instance. The server holds GPU runtime resources and state in host
and device memory, so resources in the state and execution planes outlive
the engine that created them and remain available to later engine instances.

\textbf{Independent resource management and reuse.} With ownership separated
from the engine process, \sys treats resident resources as independent
components. Each component has its own identity and its own dependencies on
specific resource attributes, so its validity can be checked without
checking unrelated resources. When a reconfigured engine attaches, \sys
selectively reuses, repairs, or rebuilds individual components and assembles
the new engine from a mix of old and new resources. Because state and
execution resources behave differently, \sys organizes them into three
complementary residencies. \emph{State plane residency} preserves data
together with its layout and placement, so affected memory regions can be
updated without rebuilding the whole state. For the execution plane,
\emph{living runtime residency} retains and repairs live runtime objects,
while \emph{dormant rebuild residency} preserves construction artifacts such
as compiled binaries and tuning results. The latter does not keep the
objects themselves, since they may no longer be valid, but makes them cheap
to reconstruct. Together, these residencies keep unaffected resources alive
and rebuild only what a configuration change invalidates.

\textbf{Ahead-of-time initialization.} Once most state- and execution-plane
initialization is gone, host-plane initialization moves to the front of the
restart path. Much of this work does not need the GPU runtime, so \sys
initializes a \emph{secondary client} during normal serving. The secondary
client prepares its host-plane environment in advance, including framework
imports and process setup, without maintaining a separate GPU runtime. If
the \emph{primary client}, which runs the serving engine, fails, the
secondary client takes over and attaches to the server's resident resources.
This moves most of the remaining initialization off the recovery critical
path and avoids duplicating GPU resources.

We implement \sys as a standalone library and integrate it with
SGLang~\cite{SGLang}. We evaluate \sys on two representative LLMs across diverse
reconfiguration scenarios. Against native SGLang, \sys accelerates engine
restarts by 14.6--19.7$\times$. Against the strongest baselines, it achieves
up to 7.1--8.3$\times$ restart speedup. When shrinking the batch sizes used
for CUDA graph capture, for example, \sys reuses the subset of graphs that
remain valid and cuts restart latency by up to 123.8~s relative to native
SGLang. \sys also returns the first token 6.8--8.3$\times$ faster than the
best baseline under reconfiguration, so the benefit appears at the moment
users observe it.

This paper makes three main contributions:
\begin{itemize}[leftmargin=*, nosep]
    \item We dissect LLM engine restarts and identify a fundamental mismatch
    between the process-level lifetimes of engine resources and their
    fine-grained dependencies. This mismatch leaves substantial reuse
    opportunities untapped across reconfigurations, and it explains why
    prior reuse techniques stop at component or configuration boundaries.

    \item We present \sys, a new architecture for fast and flexible LLM
    engine restarts. \sys decouples resource ownership from the engine
    process and enables independent resource management and
    dependency-aware reuse through layered residency, without replacing the
    existing engine runtime.

    \item We implement \sys and evaluate it across diverse LLMs and
    reconfigurations. It restarts engines 14.6--19.7$\times$ faster than
    native SGLang and up to 7.1--8.3$\times$ faster than the strongest
    baselines.
\end{itemize}

%% file: tex/02_background.tex
\section{Background and Motivation}
\label{sec:background}

\subsection{Restart-Intensive LLM Serving}

LLM serving engines are deployed as
long-running services, allowing their initialization cost
to be amortized over hours or even days of serving.
This assumption is becoming increasingly inappropriate
as serving configurations become more dynamic.
Many performance-critical configurations (e.g., the
attention backend) are determined at engine startup,
so tuning them oftentimes involves restarting the engine.

This is particularly evident in emerging RSI workflows,
where AI agents iteratively optimize the serving engine
and evaluate the resulting performance. Each trial of a
configuration requires initializing the
engine before any meaningful performance measurement
can take place. As the number of trials grows, the
initialization cost accumulates accordingly.

Meanwhile, restarts are also an integral part of online
LLM serving~\cite{Anchor,Dynamo}.
Many of these restarts are process-level events, during which the underlying
hardware remains operational. Nevertheless, restarting
an affected worker can take minutes, prolonging service
disruptions and leaving expensive GPU resources
unavailable for serving.

\subsection{Dissecting Restart Overhead}
\label{sec:bg-anatomy}

To understand the cost of restarting modern LLM engines,
we examine their initialization process and measure the
time spent in the three planes introduced in
\S\ref{sec:introduction}.

\textbf{Host plane.}
Before initializing the model on GPUs, the engine needs
to prepare a substantial host-side software stack.
This involves loading dependencies and establishing
the engine's process structure (e.g., spawning scheduler
and tokenizer processes). Much of this work is independent
of GPU resources, yet constitutes a prerequisite for
device initialization and subsequent serving.

\textbf{State plane.}
Modern LLMs require tens to hundreds of gigabytes of
model data to be loaded before serving. Weight loading
involves both data movement and transformations that
materialize weights in the layout expected by GPU
kernels (e.g., repacking quantized weights).
The engine also preallocates a KV cache pool according
to its memory budget and initializes the associated
management structures.
Beyond model data, the engine accumulates valuable
state during serving. For instance, the KV cache retains
previously computed key and value tensors, while the
n-gram corpus records token patterns for speculative
decoding. Much of the associated management state
(e.g., the KV prefix index) resides in the engine's
private host memory, as does the n-gram corpus itself.
Restarting the engine discards such accumulated state,
with performance implications that extend beyond
initialization.

\textbf{Execution plane.}
To achieve efficient GPU execution, modern serving
engines invest considerable effort in constructing
their execution environment at startup.
This involves establishing GPU contexts, loading kernel
modules, and initializing communicators.
To reduce kernel launch overhead, they further capture
CUDA graphs for a range of batch sizes,
enabling subsequent inference iterations to replay
these graphs with minimal launch overhead. The captured
graphs encode dependencies on other runtime resources
such as loaded kernels, which must
already be available during capture.

\textbf{Latency breakdown.}
We break down restart latency on
DeepSeek-V4-Flash (DeepSeek)~\cite{DeepSeek} and Qwen3-235B-A22B
(Qwen)~\cite{Qwen} in Table~\ref{tab:bg-breakdown}, 
under the same experimental settings as \S\ref{sec:eval-setup}.
To isolate engine restart overhead, we terminate the
engine with \texttt{SIGKILL} immediately after it becomes ready
and restart it under the same configuration.

\input{tex/tab-bg-breakdown}

Interestingly, the two models exhibit quite different
restart bottlenecks. While weight loading dominates
the restart of Qwen (65.2\% of 130.9\,s), it accounts
for only 38.2\% of the 101.2\,s restart time of DeepSeek.
For the latter, CUDA graph capture and warm-up alone
take 29.5\,s, despite involving far less data movement
than weight loading. Consequently, even eliminating
weight loading entirely would leave a substantial
amount of initialization work.

Another notable observation is the substantial cost
of host-side initialization, which takes over 20\,s
for both models (25.3\,s for DeepSeek and 21.6\,s for Qwen).
As GPU-related initialization is increasingly optimized,
the Host plane becomes more prominent on the restart
critical path.

\subsection{Opportunities and Challenges}
\label{sec:bg-opportunity}

The above measurements motivate us to look into the
nature of engine initialization. In particular, we
observe a considerable discrepancy between the scope
of a configuration change and the scope of the
initialization it triggers. For instance, reducing the
maximum batch size for CUDA graph capture changes the
set of graphs required for serving, yet a conventional
restart still re-initializes the whole engine from scratch.

Existing reuse mechanisms are poorly suited to such
changes. Process-level checkpointing~\cite{Singularity,Dynamo,warmctl} captures resources
as a whole, so a change in
configuration prevents the engine from benefiting
from the snapshot. GPU data persistence~\cite{Anchor,Dynamo} allows data to
outlive individual engine processes, but leaves the
costly construction of execution resources largely
unaddressed (Table~\ref{tab:bg-breakdown}).

\textbf{Opportunity: fine-grained resource reuse.}
A closer look at today's LLM engines reveals that
their resources are not as inseparable as their
architecture suggests: dependencies among resources
often involve only specific attributes.
For instance, CUDA graphs reference the addresses of
weight, whereas KV cache depends on
their values. Updating weights in place
invalidates the latter while preserving the former.
Crucially, existing libraries (e.g., CUDA) already provide a natural
boundary for separating these resources. Recent work~\cite{GVM}
demonstrates the feasibility of selectively interposing
on these interfaces, paving the way for independent
resource management from outside the engine.

\textbf{Challenge: disentangling resource dependencies.}
The presence of such a boundary, however, does not
make the resources readily separable. Many of their
dependencies remain implicit in the engine's internal
logic. For instance, a GPU memory interface exposes
the buffers holding KV contents, but not the engine's
mapping from token prefixes to KV slots.
Preserving the buffers alone is of little use if such
relationships are lost upon restart. The key challenge
is therefore to make resource dependencies explicit
and correctly reestablish them under reconfiguration,
allowing independently managed resources to work
together in a new engine.

Building on these observations, we design \sys to
manage resources independently of the engine process
and enable fine-grained reuse across reconfigurations.

%% file: tex/tab-bg-breakdown.tex
\begin{table}[t]
    \centering
    \small
    \caption{Restart latency breakdown (s).
    Other accounts for unattributed overhead
    (e.g., synchronization across ranks).}
    \label{tab:bg-breakdown}
    \begin{tabular}{lrr}
        \toprule
        & DeepSeek & Qwen \\
        \midrule
        Host prologue    & 25.3 & 21.6 \\
        Distributed init & 5.1  & 5.4  \\
        Weight load      & 38.7 & 85.3 \\
        KV pool          & 0.2  & 0.1  \\
        Graph capture    & 22.3 & 9.6  \\
        Warm-up          & 7.2  & 3.8  \\
        Other            & 2.4  & 5.1  \\
        \midrule
        Total            & 101.2 & 130.9 \\
        \bottomrule
    \end{tabular}
    
\end{table}

%% file: tex/03_overview.tex
\section{Design Overview}
\label{sec:design}

\sys sets out to meet three design goals: (1) preserving resources across
engine lifetimes; (2) minimizing the scope of reconstruction upon
reconfiguration by reusing and repairing individual resources; and (3)
retaining compatibility with existing serving engines and their
optimizations. We target engine restarts on operational servers and GPUs.

\textbf{Overall architecture.} As shown in Figure~\ref{fig:arch},
\sys adopts a client--server architecture that separates resource ownership
from the engine process. The client runs an existing serving engine, while a
long-lived residency server maintains its underlying resources. To realize this
architecture, \sys virtualizes the interfaces through which the engine
accesses GPU resources, adopting the ELF symbol interposition mechanism of
GVM~\cite{GVM} for CUDA and a preloaded shim for NCCL. Operations on
server-owned objects are forwarded through inter-procedure calls (IPCs),
while the client retains its native environment for local operations
(\S\ref{sec:primary-client}).

\input{tex/fig-arch}

To preserve the engine's view of GPU memory, the server returns its actual
virtual address (VA) upon allocation. The client can manipulate this address as usual (e.g., to
construct a tensor view), and kernel arguments containing the address can
be forwarded unchanged. Since GPU execution takes place in the server's
context, the client need not map the allocation into its own CUDA address
space. Execution objects are similarly represented by proxy handles. 
For host-resident serving state,
\sys enables direct access by the engine through shared memory,
or file-descriptor-backed ordinary memory.
\sys separates control traffic from regular IPCs. A Unix domain socket (UDS)
handles session management,
while each rank normally uses a pair of shared-memory rings for requests and
responses (\S\ref{sec:implementation}).

The \emph{primary client} (\S\ref{sec:primary-client}) serves requests using 
the resident resources. To further reduce restart latency, \sys prepares a 
\emph{secondary client} (\S\ref{sec:secondary-client}) during normal serving, 
moving much of the Host-plane initialization
off the recovery critical path. The secondary requires only a local GPU
bootstrap context, instead of a second serving runtime, and attaches to the
resident resources upon promotion (\S\ref{sec:secondary-client}).

\textbf{Independent resource management.} Addresses and handles alone do 
not tell a new engine which resources it can
reuse. \sys distinguishes the identity of a resource from its concrete
runtime bindings. During initialization, the engine declares the resources
it requires, and the server matches these declarations against its resident
objects. It then checks the dependencies of each object against the new
bindings, reusing or repairing compatible objects and reconstructing the
others. An attachment is rejected if neither reuse nor reconstruction can
be performed safely.

\subsection{Server-Side Residencies}
\label{sec:server-residencies}

\sys organizes resources into three logical residencies within the server
according to their reuse semantics.

\textbf{State plane residency} (\S\ref{sec:state-plane}) maintains model
data and accumulated serving state together with the metadata needed to
recover them. It separately manages the layout, contents, and capacity of
the data, allowing compatible allocations to survive changes to their
contents or extent.

\textbf{Living runtime residency} (\S\ref{sec:living-runtime}) retains CUDA
contexts and their live execution objects across engine instances. It
supports reuse and repair at the granularity appropriate to each object
(e.g., a graph member or a communication group).

\textbf{Dormant rebuild cache} (\S\ref{sec:dormant-rebuild}) preserves
construction artifacts (e.g., compiled binaries and tuning results) that
remain useful even when the live objects have to be reconstructed.

%% file: tex/fig-arch.tex
\begin{figure}[t]
    \centering
    \includegraphics[width=0.95\linewidth]{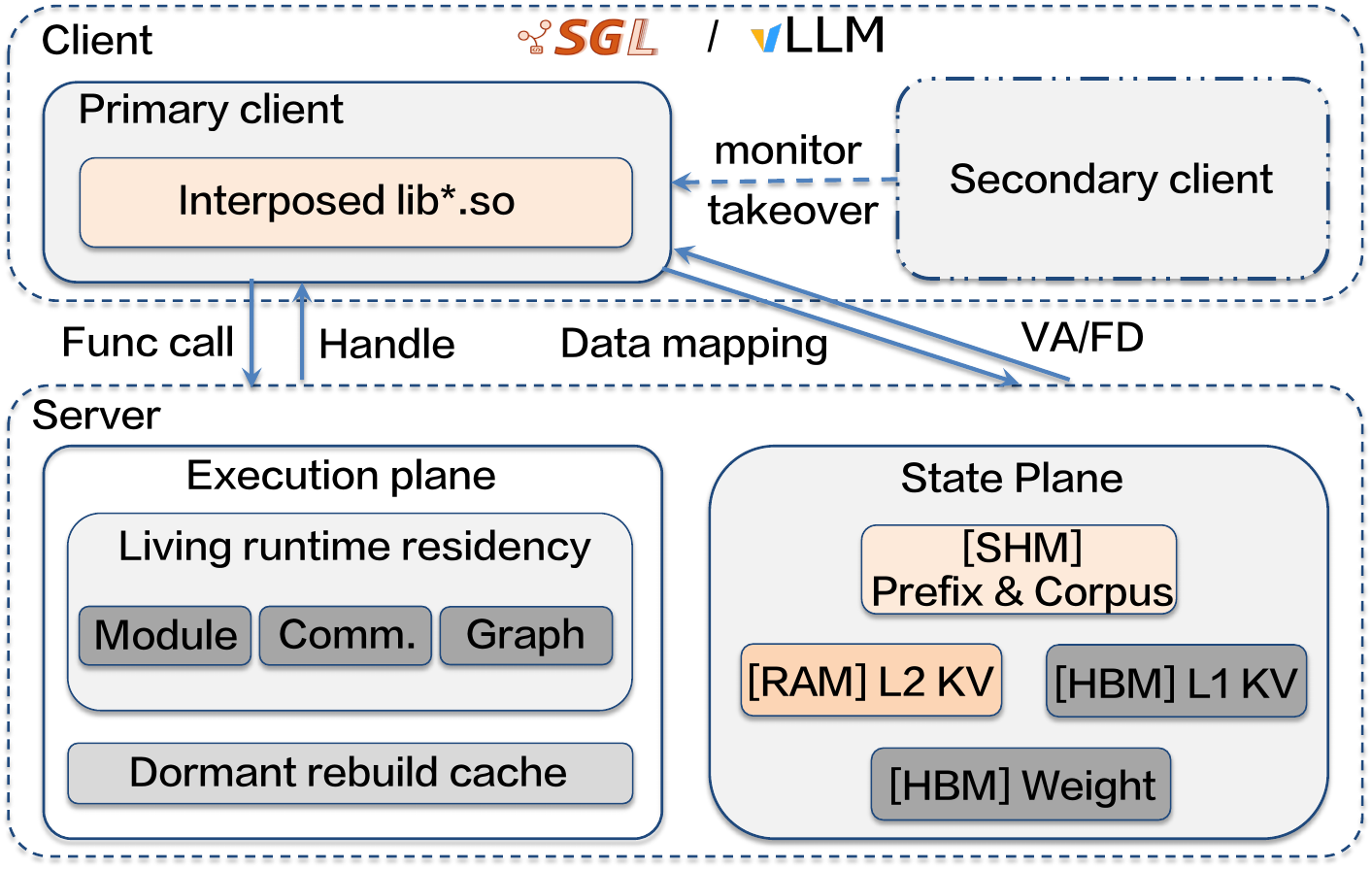}
    
    \caption{\sys architecture.}
    
    \label{fig:arch}
\end{figure}

%% file: tex/04_state.tex
\section{State Plane Residency}
\label{sec:state-plane}

While externalizing memory ownership keeps data alive across restarts, reuse
also requires the new engine to locate and correctly interpret them.
Different reconfigurations affect different properties of the state. For
instance, resizing a KV pool can change its physical extent without
changing its base address. \sys therefore characterizes resident state by
three identities, namely \emph{layout}, \emph{weight}, and
\emph{capacity}, each of which may change independently.
\sys also retains accumulated serving state such as KV cache and n-gram corpus when reusable.

\input{tex/fig-capacity}
\subsection{Identities}

\subsubsection{Layout Identity}
\label{sec:layout-identity}

Layout identity establishes the interpretation of resident data. Consider
a change to the attention backend: KV tensors representing the same tokens
may organize their head and token dimensions differently (e.g., NHD versus
HND). Even an unchanged memory allocation would then be interpreted
differently by the new engine. \sys identifies state within a model
namespace and characterizes its KV geometry (e.g., tensor layout and 
partitioning across ranks). A namespace or geometry mismatch
prevents attachment to state requiring the old interpretation. Since a
single logical KV pool can span multiple ranks, layout compatibility must
be established collectively. The identity fields are detailed in
\S\ref{sec:implementation}.

\subsubsection{Weight Identity}
\label{sec:weight-identity}

The contents and materialization of model weights have different semantics.
A model upgrade (e.g., from DeepSeek-V4-Flash~\cite{DeepSeekURL} 
to DeepSeek-V4-Flash-0731~\cite{DeepSeek0731URL}) may change parameter values
even if the materialized layout remains the same. Conversely, the same
checkpoint can be materialized differently under different parallel
configurations. \sys distinguishes the two properties through a
\emph{source digest}, which identifies the checkpoint contents, and a
\emph{materialization digest}, which characterizes the loader and the
representation of its resulting tensors (e.g., shapes, strides, and rank
placement). These digests identify weight within its namespace;
the actual allocation addresses are maintained separately.

\textbf{Selective weight materialization.} Loading weights involves both
moving checkpoint data to GPUs and transforming them into the form expected
by kernels (e.g., repacking quantized tensors). By retaining the final
materialized tensors, \sys can eliminate both costs for compatible weight
sets. In particular, the replacement engine constructs its own model
objects but binds their parameters and buffers to the existing allocations.

Not all ranges of a resident weight set necessarily remain valid. If some
ranges are dirty or have lost their backing, \sys identifies the affected
storage objects and restores them from the original checkpoint, leaving
other tensors untouched. Where the previous placement can be recovered,
this also preserves their VAs. The server makes the repaired set available
only after all required writes and allocation bindings have been validated.
A different source or incompatible materialization requires native weight
loading. Importantly, the weight identity determines the validity of KV
contents computed with the weights, whereas graphs depend on the weight
bindings and execution parameters. \sys checks the latter independently
(\S\ref{sec:graph-residency}).

\subsubsection{Capacity Identity}
\label{sec:capacity-identity}

Adjusting the KV capacity (e.g., SGLang's \texttt{mem-fraction-static}) can
lead to extensive reallocation. The impact extends beyond the pool itself:
its relocation can invalidate the execution objects that reference it.
Fortunately, the VA range of an allocation need not change with the amount
of physical memory backing it.
Figure~\ref{fig:capacity} illustrates the KV pool reuse mechanism.

\textbf{Stable virtual addresses.} \sys uses CUDA's virtual memory
management (VMM) interfaces to reserve a VA range for the maximum
anticipated pool capacity, but maps physical memory only for the active
portion. Upon a restart, the server uses its allocation journal to locate
the corresponding pool allocations. To increase their capacity, it maps
additional memory at the end of each reserved range; to decrease it, it
releases the unneeded backing at the end. In both cases, the common part
of each allocation retains its VA and physical backing. The server
coordinates resizing across ranks and rebuilds the pool when a request
cannot be accommodated within the reservation.
As illustrated, when increasing the memory fraction from 0.8 to 0.9, \sys can
retain the weights and communicators, and extend the KV backing.

\subsection{Recovering Serving State.} 
Retaining KV backing saves allocation work, but reusing the computations
that produced the cached contents requires recovering the prefix
index and allocation state. An internally consistent snapshot of the prefix index can nevertheless
become stale if a referenced slot is reused for a different prefix.

\textbf{Preserving the index.} \sys maintains the persistent part of the
radix tree in an offset-based host-memory representation, so its structure
does not depend on the engine's address space. At an idle boundary, each
rank synchronizes the GPU, seals a snapshot of its metadata, and records
a GPU-computed fingerprint of the corresponding retained contents (a
\emph{content witness}). The server commits an epoch only when snapshots
for that epoch have arrived from all ranks. Consequently, an interrupted
publication cannot leave the new engine with a mixture of index versions.

\textbf{Recovering the contents.} The snapshots preserve the metadata, but
the GPU pages continue to be used during serving. When a new engine
attaches, \sys checks that the referenced slots still belong to the
expected allocations and that their contents match the recorded witness,
in addition to checking the model and layout identities. From the
validated index, the engine reconstructs the allocator's free lists and
creates fresh request-specific state. This recovers completed prefixes
at fixed pool capacity without copying KV tensors, complementing the
backing resize mechanism in \S\ref{sec:capacity-identity}.

\sys uses a similar approach to preserve the n-gram corpus for speculative
decoding: the trie uses offsets instead of process-local pointers, and a
snapshot is committed after pending updates have drained. Its reuse also
depends on the tokenizer and corpus representation. For
hierarchical KV caching, a separate sharing path lets the server retain
host-memory backing and the client map it directly.

%% file: tex/fig-capacity.tex
\begin{figure}[t]
    \centering
    \includegraphics[width=0.95\linewidth]{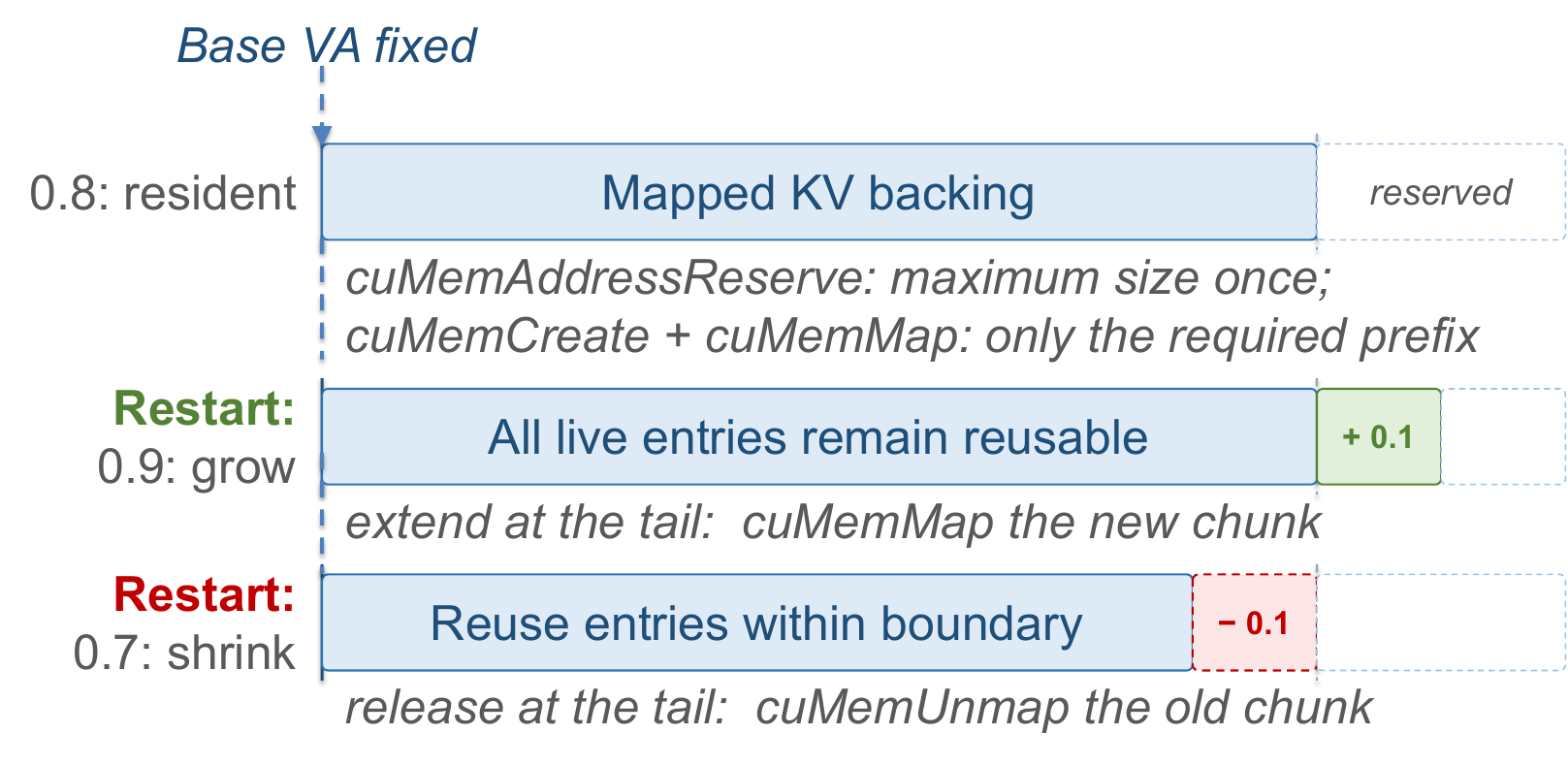}
    
    \caption{\sys KV pool reuse mechanism.}
    
    \label{fig:capacity}
\end{figure}

%% file: tex/05_execution.tex
\section{Execution Plane Residency}
\label{sec:execution-plane}

\subsection{Living Runtime Residency}
\label{sec:living-runtime}

Unlike data, execution objects (e.g., CUDA graphs) are bound to the contexts
in which they are instantiated. \sys keeps the server's CUDA contexts alive
across engine restarts and returns proxy handles for validated resident
objects. The unit of reuse and its validity conditions depend on the
semantics of each object. Streams and events encode session-specific
ordering state; \sys establishes them for each new session.

\subsubsection{Kernel Modules and Libraries}
\label{sec:module-residency}
\label{sec:execution-modules}

Different builds of a kernel can expose identical function symbols.
\sys therefore identifies executable code by its image contents, image
kind, and target architecture. When the engine loads an image, the server
can return a handle to the corresponding resident module in its serving
context. Changes to one kernel family therefore need not invalidate 
unrelated code. A library is treated as an image containing one or more 
modules; its bytes are retained in a bounded blob store.

The image does not, however, fully characterize the runtime state of
its functions (e.g., launch attributes and device globals). \sys treats
these mutable properties separately: the attributes and resource bindings
required by a graph must be validated even when the executable image
matches. This allows code reuse without assuming equivalence of all its
runtime effects.

\subsubsection{CUDA Graphs}
\label{sec:graph-residency}
\label{sec:execution-graphs}

CUDA graphs encapsulate both an execution structure and concrete bindings
to runtime resources. Consider relocating a buffer used by a graph: the
captured kernel sequence remains useful, but its recorded addresses are
no longer valid. To reuse the structure without blindly replaying its
bindings, \sys explicitly captures the dependencies of each graph.

\input{tex/fig-cg}

\textbf{Graph manifests.} Serving engines typically capture a family of
graphs for different batch sizes, which we term a \emph{graph ladder}.
The engine declares the members it requires, and the server inspects the
captured graphs to construct manifests describing their topology, operation
parameters, and resource dependencies. A key distinction is that the
manifest records the meaning of a device address, not just its value.
For instance, a kernel argument referencing a tensor at an offset from a
buffer's base address is associated with that allocation and offset.
References to loaded functions and communicators likewise identify their
underlying runtime objects.

During initialization of a new engine, \sys replays the recorded allocation
bindings to recover the buffers and workspaces used by the graphs. An
address match alone is insufficient, since the same address may have been
assigned to a different object. By checking the manifest against the new
bindings, the server determines which graph members remain valid and which
have repairable dependencies. Unresolved dependencies preclude reuse;
admission of the family is coordinated across ranks.

\textbf{Graded graph reuse.} \sys distinguishes four outcomes according to
how much of the captured execution can be preserved.
Figure~\ref{fig:cg} illustrates the reuse mechanism.

\emph{Full reuse.} When the requested graph members and their dependencies
match, \sys directly replays the resident executable graphs or instantiates
them from retained source graphs. The engine skips its capture procedure.

\emph{In-place update.} When the topology and code remain compatible but
supported resource bindings change (e.g., a relocated buffer), \sys uses the
manifest to locate and validate the affected node parameters. It updates the
retained source graph and applies the changes to the executable graph via
\texttt{cuGraphExecKernelNodeSetParams} or \texttt{cuGraphExecUpdate},
depending on the update. The server checks the repaired bindings and driver
results before replay.

\emph{Subset reuse.} Shrinking the graph ladder can leave a complete set 
of required members in the original
family. Therefore, \sys adopts the compatible members after
revalidating their allocation references, excluding the unneeded members
from the new family.

\emph{Full recapture.} Graphs within a family can share capture pools and
allocation assumptions. Establishing compatible bindings for an enlarged
or partially overlapping family requires more than matching its existing
members. \sys currently recaptures such a family, as well as families
whose dependencies cannot be repaired. Other graph families can still be
reused independently.

\subsubsection{Communicators}
\label{sec:communicator-residency}

Unlike local execution objects, communicators encapsulate relationships
among ranks. Even if each rank finds a compatible communicator, the
candidates may originate from different creations of the same logical
group. Combining them would not establish a valid collective. \sys
therefore identifies communicators by both their communication configuration
and runtime incarnation. Each rank checks its candidate, and the group
verifies that all candidates belong to the same previous incarnation.
A mismatch prevents reusing the group.

Reuse also depends on the state of the previous session: \sys fences the
old client and requires its collectives to be quiescent before granting
access to the new client. If a communicator cannot be retained safely,
its dependent graphs lose their reuse eligibility as well.

\subsection{Dormant Rebuild Cache}
\label{sec:dormant-rebuild}

Even when a live execution objects become invalid, some of its construction 
work may remain useful. For example, changing tensor parallelism
can change resource placement without changing the compiled code of a
kernel. \sys separates these construction artifacts from their live
instances in a dormant rebuild cache. Compiled module and library images
(e.g., cubins, fatbins, and PTX) are stored as immutable, content-addressed
entries, so an identical image need not be transferred again when loading
it into a context. Autotuning results are indexed by their workload and
tuning environment, allowing compatible results to be restored before
tuning. \sys also leverages file-backed compilation and tuning caches at
the corresponding framework initialization stages. Cache misses follow the native path.

%% file: tex/fig-cg.tex
\begin{figure}[t]
    \centering
    \includegraphics[width=0.95\linewidth]{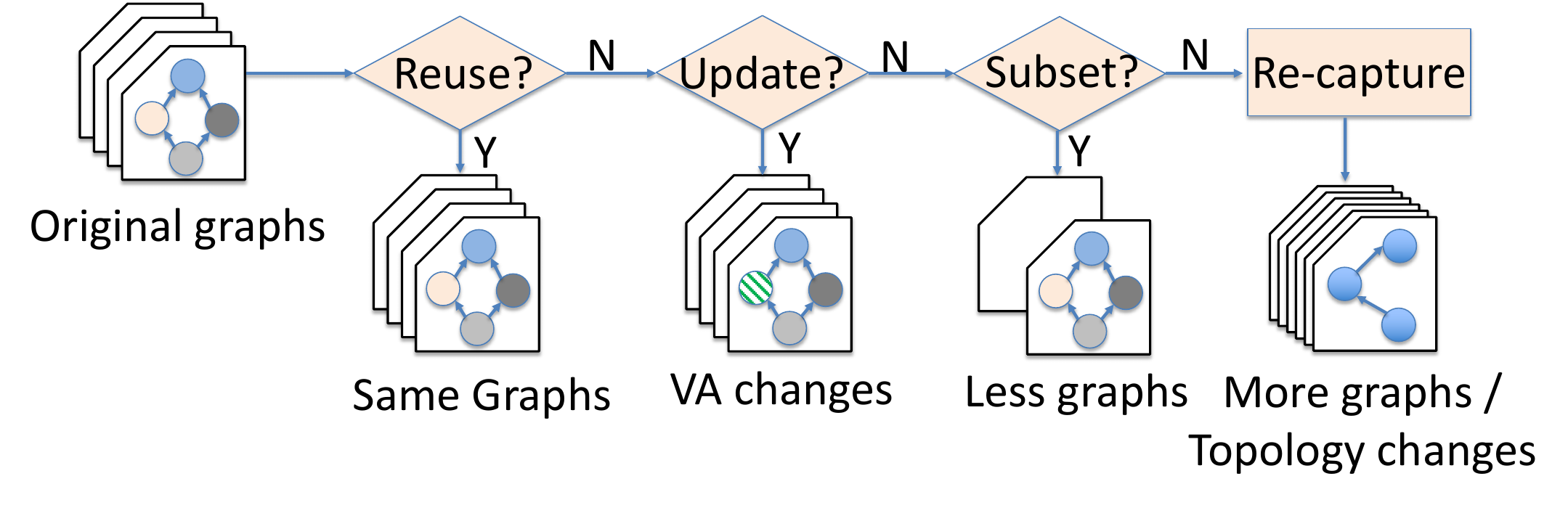}
    
    \caption{\sys CUDA graph reuse mechanism.}
    
    \label{fig:cg}
\end{figure}

%% file: tex/06_client.tex
\section{Engine Clients}
\label{sec:clients}
\label{sec:engine-clients}

\subsection{The Primary Client}
\label{sec:primary-client}
\label{sec:client-primary}

\textbf{Selective virtualization.} External resource ownership does not
require forwarding every GPU API call. \sys retains a native driver binding
and a local CUDA context for operations that concern the client's own
runtime (\S\ref{sec:impl-client-integration}), while the server's
context owns the actual serving resources. This is particularly
important for CUDA's internal export tables because the runtime
rejects copied tables even when their contents are identical. During
initialization the client binds its session to the corresponding device
at the server, while retaining its own context for local operations.

\textbf{Efficient resource access.} Since many GPU operations are 
asynchronous from the CPU, they need not
block on each round trip across the client--server boundary. \sys pipelines
submissions whose results are not immediately needed, collecting their
replies at dependency boundaries. A graph replay requires only one
submission regardless of the number of kernels it contains. Moreover, some
queries can be resolved from local knowledge: for example, an event whose
record precedes the known completion watermark of its stream can be
reported as completed without contacting the server.
Frequently accessed CPU data structures (e.g., the prefix index) are
likewise manipulated locally, with shared backing or committed snapshots
retained at the server. The transport and data movement
mechanisms are detailed in \S\ref{sec:impl-state-plane}.

\subsection{The Secondary Client}
\label{sec:secondary-client}
\label{sec:client-secondary}

As shown in \S\ref{sec:background}, the host prologue alone takes over 20\,s
for both evaluated models. Pre-initializing an entire backup
engine~\cite{Dynamo} can hide this cost but requires additional GPU memory
resources. With resource ownership separated from the engine, \sys can
prepare the host environment of a replacement without duplicating its
serving runtime on GPUs.

\textbf{Ahead-of-time initialization.} \sys starts a secondary client during
normal serving, preparing its host-side components (e.g.,
framework imports and configuration parsing) and retaining a local CUDA
bootstrap context. It registers with the server as a waiting candidate
and parks before constructing the worker scheduler. At this point it has
not acquired the serving context, so its GPU footprint is limited to
bootstrap. The standby is prepared for the primary's configuration.

\textbf{Safe promotion.} Upon primary failure, \sys withdraws its
serving route. To ensure that the two engine instances do not modify the
same resources concurrently, the server fences the old session and drains
outstanding operations before granting access to the secondary. Admission
is coordinated across ranks; the candidate receives access to the resident
runtime only after the handover is safe.
The secondary then resumes initialization through the usual resource
attachment path, obtaining validated GPU resources and recovering compatible
host state. Once all ranks are
ready and the health checks pass, the new engine starts serving requests.

%% file: tex/07_implementation.tex
\section{Implementation}
\label{sec:implementation}

We implement \sys as a residency layer beneath the serving engine, rather
than as a replacement framework, with 66.1K lines of C++ code and 29.3K lines of
Python code.\footnote{We used AI agents to assist with implementation,
and all code was manually cross-reviewed and tested by multiple developers.}
We integrate \sys with SGLang v0.5.12, supporting both
colocated and disaggregated prefill--decode (PD) deployments.

\subsection{Server-Side Residencies}
\label{sec:impl-core}

\subsubsection{State Plane}
\label{sec:impl-state-plane}

The state plane encodes the identities
using 4 digests. The namespace digest covers the engine and canonical
model path. The KV layout digest includes page size, head dimensions,
layer range, dtype, pool class, parallelism, and speculative-decoding
settings. The source digest hashes a manifest of shard names, sizes,
and content hashes, with a validated metadata index avoiding repeated
hashing. The materialization digest covers the model class, loader and
post-processing semantics, tensor layouts (e.g., strides and storage
offsets), and rank placement; actual VAs are recorded separately.
Range repair uses a session-bound token and commits the weight record
only after validating the expected writes and backing.

The server implements growable KV pools using \texttt{cuMem\allowbreak Address\allowbreak Reserve},
\texttt{cuMem\allowbreak Create}, and \texttt{cuMemMap}, releasing unused backing with
\texttt{cuMem\allowbreak Unmap} and \texttt{cuMem\allowbreak Release}.
The allocation journal records reserved ranges,
while slot windows specify active and reserved sizes. The server resizes
backing at arena-chunk granularity and scopes slot admission to a pool
generation incremented on pool rebuild. For historical KV recovery,
prefix index tree nodes and edges use flat integer records, with per-rank
metadata snapshots stored in sealed shared memory regions. 
The allocator reconstructs prefix cache; GPU content witnesses validate the retained contents.
For L2 backing sharing, the client maps the host pool with \texttt{mmap}, and the server retains
the file descriptor and registers its mapping with CUDA.

\subsubsection{Execution Plane}
Module image identity hashes a domain tag, image kind, byte length,
contents, and target architecture. Live modules are indexed by image
identity and device; library images reside in a budgeted blob store.
Autotuning results are indexed by workload, device, rank, and tuner schema.
Graph manifests record topology, kernel identities and arguments,
allocation references, launch attributes, and memcpy/memset nodes.
The server validates allocation generations and runtime dependencies
(e.g., attention workspaces) and repairs supported kernel and copy nodes
using typed parameter updates. Communicators are indexed by scope,
creation ordinal, and device; a hash of the original NCCL unique ID
identifies the retained incarnation.

\subsection{Client--Server Interaction}

\subsubsection{Client Integration}
\label{sec:impl-client-integration}

We adopt GVM's ELF symbol rewriting mechanism~\cite{GVM} to construct
the CUDA shim. We rename selected symbols in a copy of the
native driver to internal implementation symbols and expose the original
names through wrappers in a replacement \texttt{libcuda.so.1}. We change
the driver copy's \texttt{SONAME} and link it as a dependency of the wrapper. The
launcher selects the latter through \texttt{LD\_LIBRARY\_PATH}. We wrap
\texttt{cuGetProcAddress} for dynamically resolved entry points and
intercept libraries through \texttt{LD\_PRELOAD}. At engine startup,
version-specific import hooks (e.g., via \texttt{sitecustomize}) and
patches integrate these mechanisms with the engine's serving logic.

The client retains six native bootstrap calls
(\texttt{cuInit}, \texttt{cuDeviceGet}, \texttt{cuDevice\allowbreak GetCount},
\texttt{cuDevice\allowbreak Primary\allowbreak Ctx\allowbreak Retain}, \texttt{cuDevice\allowbreak Primary\allowbreak CtxRelease},
and \texttt{cuCtx\allowbreak SetCurrent}), caches allocation ranges and function 
handles, and packs kernel arguments using cached parameter layouts.
Before parking at scheduler initialization, the secondary registers its PID,
process start time, generation, configuration, and boot nonce. The server
coordinates admission across ranks; publication requires group readiness
and health checks, with optional deterministic canaries.

\subsubsection{Efficient Forwarding Path}
\label{sec:impl-forwarding}

We optimize the IPC forwarding path along three dimensions:

\textbf{Shared-memory transport.} Each rank normally uses two
single-producer, single-consumer rings (8 MiB for requests and 1 MiB
for responses by default), with ordered descriptor passing and fallback
transport over UDS. Ring operations spin for up to 60\,$\mu$s before
blocking on a futex. For synchronous event, stream, and context waits
outside capture, the client releases the send lock after recording a
reply ticket, allowing concurrent submissions.

\textbf{Pipelined submission.} The submission window in
\S\ref{sec:primary-client} allows up to 128 outstanding frames. Replies
are collected in order when the window fills or a dependent result is
needed, reporting deferred errors. Eligible NCCL group
frames omit individual replies and report errors at group end. Graph
launch frames carry the executable handle and stream.

\textbf{Optimized data movement.} For eligible non-capture H2D transfers,
payloads up to 32 KiB are inlined, and eligible payloads up to 2 MiB can use
server-side pinned staging with asynchronous device copies and events
for slot reuse. Transfers from eligible file mappings can instead carry
file and range references. Releasing backing storage or starting graph capture drains
the staging pool. Transfers involving registered shared host memory carry
the server's device-view address and length, avoiding intermediate staging
copies. Other transfers fall back to staging or synchronous copies;
D2H to non-shared memory waits until the data is readable.

%% file: tex/08_evaluation.tex
\section{Evaluation}
\label{sec:eval}

\subsection{Experimental Setup}
\label{sec:eval-setup}

\textbf{Models.} We use DeepSeek-V4-Flash (DeepSeek)~\cite{DeepSeek} and
Qwen3-235B-A22B (Qwen)~\cite{Qwen}, with maximum context lengths of 1M and 
256K, respectively. Both are sparse mixture-of-experts (MoE) models
at production scale, and they have different startup bottlenecks
(\S\ref{sec:bg-anatomy}). Unless stated otherwise,
the \texttt{mem-fracion-static} argument in SGLang is 0.8 and the decode CUDA graph ladder holds 16
batch sizes.

\textbf{Testbed.} Each server running in a virtual machine has 
8 H100 GPUs connected by NVLink, and
inter-node connection over RDMA. By default, an experiment
uses one server with tensor parallelism (TP) across all 8 GPUs. The
PD-disaggregated experiments use two servers.

\textbf{Baselines.} We compare against three restart mechanisms.
\emph{SGLang} restarts from scratch: no weights, KV pages, or execution state
survive.
\emph{Anchor}~\cite{Anchor,AnchorRepo} keeps weights and KV pages in a
separate owner and reattaches them to the new engine, which rebuilds the
execution plane. The open-source prototype is built on vLLM, so we port its
weight- and KV-reuse semantics to SGLang. Its KV reuse needs an unchanged
configuration; otherwise the pool is rebuilt.
\emph{Dynamo}~\cite{Dynamo} runs with a GPU memory service (GMS) for 
weight persistence, and a shadow process that duplicates the whole 
GPU execution plane at the cost of occupying GPU memory. Our virtual-machine testbed does
not support CRIU, so we do not use its snapshot path, and this baseline keeps
weights but no host or execution image. Although snapshots are not supported, 
the restart through GMS and shadow are the faster path because snapshots 
need to load images from disk.
When reuse does not apply, \emph{Dynamo} and \emph{Anchor} fall back to an ordinary restart.

\input{tex/fig-exp-e2e-ttr}
\input{tex/fig-exp-e2e-ttr-breakdown}

\textbf{Methodology.} A restart starts with a \texttt{SIGKILL} of the serving
process and ends when the replacement is ready to serve.
Post-fault time to first token (TTFT) reports the response time to the first request. The
living runtime and the state plane stay alive unless stated otherwise, so the
experiments measure failure of the engine process, not of the residency
server. We run each configuration five times and report the mean.
Every run checks a fixed prompt against a recorded output hash. A cold start clears all
caches, including compilation caches and the checkpoint page cache; a warm
restart follows \texttt{SIGKILL} without clearing any cache. We report the mean value.

\subsection{End-to-End Results}
\label{sec:eval-e2e}

We kill a serving engine and restart it under one of seven configurations:
\begin{itemize}[leftmargin=*, nosep]
    \item E1.1: the same configuration, to verify all residencies;
    \item E1.2: a checkpoint with randomly modified weights and the same
        architecture, to verify \S\ref{sec:weight-identity};
    \item E1.3: a larger KV pool capacity, to verify \S\ref{sec:capacity-identity};
    \item E1.4: a smaller decode graph ladder, to verify \S\ref{sec:graph-residency};
    \item E1.5: a larger decode graph ladder, also to verify \S\ref{sec:graph-residency};
    \item E1.6: a different attention backend, to verify \S\ref{sec:module-residency};
    \item E1.7: attention switched from tensor parallelism (TP) to data
        parallelism (CP), to verify all residencies.
\end{itemize}

Table~\ref{tab:eval-support} shows what each mechanism keeps in each case.
Anchor keeps state-plane data and rebuilds execution resources. Dynamo with
GMS keeps only weights and execution plane only under the same configuration. 
\sys{} checks every unit against its dependencies,
keeps the units the change does not touch, and rebuilds the rest. After a
layout change, \sys{} rebuilds state and live execution resources but can
still use compiled artifacts from the dormant rebuild cache.

\input{tex/tab-exp-support}

\subsubsection{Restart Time}
\label{sec:eval-e2e-restart}

\sys{} restarts fastest in all reconfiguration scenarios
(Figure~\ref{fig:eval-e2e-ttr}). Its gain over the best baseline ranges from
1.4$\times$ (Qwen) and 2.2$\times$ (DeepSeek) on modified weights to
7.1$\times$ and 8.3$\times$ on capacity growth. Comparing with SGLang,
\sys achieves up to 19.7$\times$ (Qwen) and 14.6$\times$ (DeepSeek) restart speedup.
Such gain follows what the change invalidates. 
Capacity growth and ladder shrink leave the execution
plane intact; a backend change rebuilds only the affected execution
resources; ladder growth recaptures only the graph family; modified
weights force a weight reload and KV drop but keep the host prologue
and execution plane. The baselines show no such spread: in E1.3--E1.6 they
rebuild the whole execution plane at roughly the same cost, and in E1.2 and E1.7 they
also lose the weights and fall back to a naive restart.

Two rows mark the limits. With an unchanged configuration Dynamo is about
3\,s faster (1.8$\times$), because \sys{} spends that time attaching to the
server, validating each retained unit, and running canaries. With a layout
change every mechanism lands near a naive restart, but \sys{} still saves
about 2\,s from the dormant rebuild cache.

Figure~\ref{fig:eval-e2e-ttr-breakdown} shows where the savings come from. In E1.1,
\sys{} removes the 21.6\,s/25.3\,s host prologue from the restart path and
restores weights in 1.31\,s/1.13\,s instead of re-reading the
84.8\,s/39.4\,s checkpoint, reducing restart to 6.6\,s/7.0\,s. In E1.2, a new
checkpoint invalidates only the weights; \sys{} still reuses the entire
execution plane, so it restarts in 92.7\,s/44.7\,s against 129.6\,s/99.4\,s 
for SGLang. In E1.4, it reuses captured CUDA graphs (2.50\,s/2.32\,s 
against 9.60\,s/22.20\,s), keeping restart at 8.8\,s/9.1\,s.

\subsubsection{Time to First Token}
\label{sec:eval-e2e-ttft}

We use an online serving trace to evaluate the TTFT after the engine crashes.
Figure~\ref{fig:eval-e2e-ttft} shows the time from \texttt{SIGKILL} to the
first token for E1.1, E1.2, and E1.4. For short inputs, restart time
dominates. In E1.1 at 1K tokens, Dynamo reaches the first token 1.8$\times$
sooner than \sys{}. As inputs grow, prefill dominates and retained KV becomes
the larger term. At 256K on Qwen and 1M on DeepSeek, \sys{} reaches the first
token in 22.3\,s and 48.1\,s, against 49.8\,s and 128.4\,s for Dynamo
(2.2$\times$ and 2.7$\times$), and it is 7.9$\times$ and 4.7$\times$ faster
than SGLang.
In E1.2 and E1.4, \sys{} is fastest at every input length. A ladder shrink
keeps both the execution plane and the KV prefix, so \sys{} is 4.2$\times$
(Qwen) and 3.9$\times$ (DeepSeek) faster than Dynamo at the longest input.
Modified weights invalidate KV, so the gain shrinks and comes
from the retained execution resources alone.
This is because \sys retains KV cache and reuse them after restart.
In our evaluation, prefix cache hit ratio reaches 81.8\%.

\input{tex/fig-exp-e2e-ttft}

\subsection{KV Pool Reuse}
\label{sec:eval-capacity}

We start at a \texttt{mem-fracion-static} of 0.8 and restart at 0.9 and at 0.7.
The results are listed in Table~\ref{tab:eval-capacity}.
Resizing a retained pool is much cheaper than building a new one. 
Hot resizing cuts KV-pool initialization by 6.1--7.2$\times$
on Qwen and 5.3$\times$ on DeepSeek, for both growth and shrinkage.

\input{tex/tab-exp-capacity}

Stable addresses let \sys{} separate building the pool from keeping its
contents. Growth maps only the new tail and moves no live entry. Shrinkage
unmaps the tail and evicts only the entries outside the new boundary. In both
cases the surviving prefix stays usable by the new engine. This enables dynamically
scaling the KV pool while keeping most of the already-computed KV cache,
thereby saving redundant computaiton.

\subsection{CUDA Graph Reuse}
\label{sec:eval-cg}

We evaluated the graded graph reuse (\S\ref{sec:execution-graphs}): 
an unchanged ladder (L1, full reuse), a buffer relocation that changes
only addresses (L2, in-place update), a shrink to a contained ladder (L3,
subset reuse), and a growth or member change (L4, full recapture). In this 
experiment, we use a 256-entry ladder instead of the default 16
entries; L3 keeps half of it.

All three reuse levels avoid nearly all of the recapture cost
(Table~\ref{tab:eval-cg}). L1 takes under 1\,s, L2 and L3 take 5--9\,s, and
L4 takes about 240\,s on both models. L1--L3 thus cut graph time by at least
96\% against L4.

\input{tex/tab-exp-cg}

The cost order is L1 $<$ L3 $<$ L2 $\ll$ L4, and it follows how much graph work
each path does. L1 reattaches graphs without touching their nodes. L3
reattaches half the entries and spends nothing on the half it drops, but it
still validates each retained graph against its recorded parameters and
virtual addresses. This is why L3 is slower than L1. L2
rewrites node parameters for all entries and takes about 1.2$\times$ the L3 time. L4
recaptures every entry and takes 33.5$\times$ (Qwen) and 44.7$\times$
(DeepSeek) the L3 time.

\subsection{Secondary Takeover}
\label{sec:eval-secondary}

We measure the restart time gain of the secondary client.
The secondary is excluede and \sys must run the host-side prologue itself.
The results show that restart
takes 18.4\,s (Qwen) and 21.7\,s (DeepSeek) longer, which are 3.8$\times$ and
4.1$\times$ the original restart time. The secondary removes this overhead because it has
already run the host prologue and parks before the attachment.
Moreover, the secondary client occupies only about 526\,MiB GPU memory 
for both models because it initializes model-agnostic prologue. 
By contrast, in the end-to-end
experiment, the shadow process of Dynamo comnsumes 4.7\,GiB (DeepSeek) to 8.3\,GiB (Qwen).


\subsection{IPC Overhead}
\label{sec:eval-ipc}

\subsubsection{End-to-End Serving}

\input{tex/fig-exp-ipc}

We evaluate the serving performance on two workloads. The decode-intensive workload 
has input length of 8K and output length is 16K on average, with concurrency 8; 
while it is 4K and 0.25K for the prefill-intensive workload, with concurrency 16.
Figure~\ref{fig:eval-ipc} compares serving performance of \sys{} with 
SGLang, reporting relative TTFT, TPOT, end-to-end latency, 
and output throughput changes. As illustrated, the
differences are small and do not form a consistent penalty: some workloads run
slightly faster with \sys{}, others slightly slower, no workload is slower on
every metric. For instance, when serving with \sys, TTFT
drops 7.2\% at the prefill-intensive workload, while it rises 2.3\% at the other.
This is because our forwarding optimizations (\S\ref{sec:impl-forwarding})
remove most of the overhead on the client--server path. 
In steady state, \sys{} introduce negiable serving overhead.

\subsubsection{Per-Operation Dispatch}

Table~\ref{tab:eval-ipc-micro} lists the repeated operations. \emph{Kernel launch (empty)}
submits a kernel that does no work. \emph{Kernel launch (16 args)} submits
the same kernel with 16 arguments, so it pays for the argument block too.
\emph{Launch + event sync / 64} blocks on one event every 64 launches, the
way frameworks often batch. \emph{Launch + stream sync (RTT)} waits for the
whole stream after each launch, so it measures one full round trip.
\emph{Event query (completed)} polls an event that has already finished.
\emph{16\,KiB H2D copy} is a small host-to-device copy, and only the native
path is timed. 

The forwarded path is cheaper on each operation: 16.0$\times$ for
an empty launch (1.6 to 0.1\,$\mu$s), 2.5$\times$ for a launch followed by
a blocking stream synchronization (6.7 to 2.7\,$\mu$s), and 6.0$\times$ for
a query on a completed event (1.2 to 0.2\,$\mu$s). Launches gain most
because the client batches and pipelines them, and returns once a frame
enters the ring without waiting for the server. The round-trip
gain comes only from the forwarding path due to synchronization.
All of these costs stay off the serving critical path, which matches
the results above.

\input{tex/tab-exp-ipc-micro}

\subsection{N-gram State Reuse}
\label{sec:eval-ngram}

Qwen runs n-gram speculative decoding, and \sys{} keeps its corpus in 
shared memory. We restart the engine and measure 
the average accepted length and TPOT over successive request windows 
with the corpus retained and discarded during restart. Each token is decoded
greedily (temperature $=0$, top\_p $=1$, seed $=42$), generates at most 128
tokens. DeepSeek does not support this n-gram path.
We use MATH-500~\cite{lightman2024let,MATH500} and Spider~\cite{yu2018spider,Spider} dataset in this experiment.

Retaining the corpus helps on both datasets (Figure~\ref{fig:eval-ngram}).
On Spider, accepted length rises by 28.9--37.2\% and TPOT falls by
16.1--23.8\% over the first 32 requests. The gap narrows as requests
accumulate but persists: retention still saves 16.3\% accepted length and
11.5\% TPOT at requests 33--64, and 2.4\% and 0.6\% at requests 97--128.
MATH500 shows the same trend: accepted length rises
by 5.5--9.4\% and TPOT falls by 1.6--4.4\% over the first 32 requests, and
the gaps shrink to 2.4\% and 0.1\% by requests 97--128.
The gap closes because both modes converge to the same steady
corpus as requests accumulate. Reuse removes corpus
warm-up from restart rather than raising steady-state throughput.

\subsection{PD-Disaggregated Deployment}
\label{sec:eval-pd}

A prefill and a decode engine can fail independently, so we \texttt{SIGKILL}
one side at a time, leave the other serving, and restart the failed side under
the same configuration. Table~\ref{tab:eval-pd} reports the time from 
\texttt{SIGKILL} until the deployment becomes ready.

\sys{} cuts readiness by 4.7--6.4$\times$ (Table~\ref{tab:eval-pd}). Readiness
is similar for both models and both sides because only one engine is rebuilt:
the failed side attaches to its own resident resources while the surviving
side keeps running. Native recovery has no such mechanism, so the failed side
pays for a full restart. Dynamo with GMS and Anchor does not support 
PD-disaggregated deployment in the restart scenario yet.

\input{tex/fig-exp-ngram.tex}

%% file: tex/fig-exp-e2e-ttr.tex
\begin{figure*}[t]
\centering
\includegraphics[width=\textwidth]{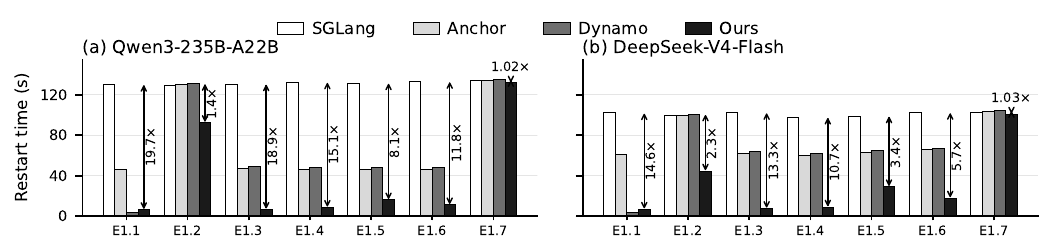}

\caption{Restart time under seven scenarios.}

\label{fig:eval-e2e-ttr}
\end{figure*}

%% file: tex/fig-exp-e2e-ttr-breakdown.tex
\begin{figure}[t]
\centering
\includegraphics[width=\linewidth]{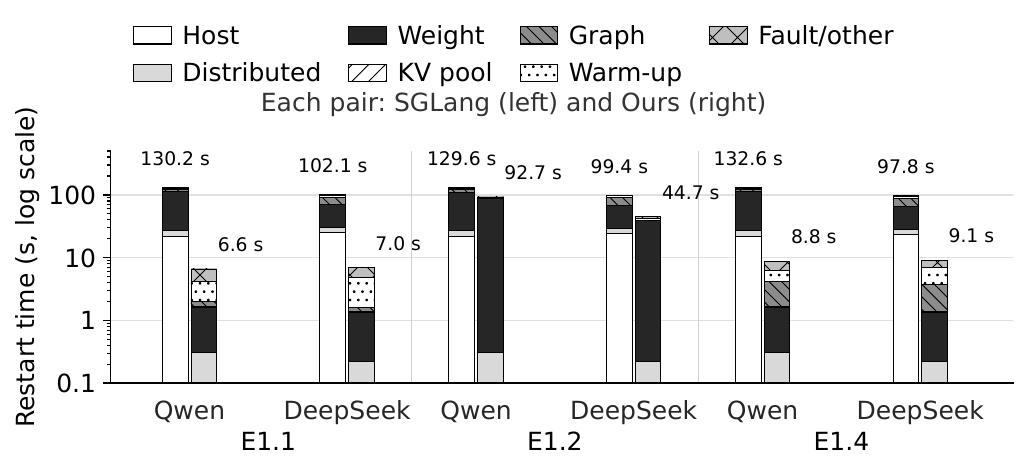}

\caption{Restart time breakdown.}

\label{fig:eval-e2e-ttr-breakdown}
\end{figure}

%% file: tex/tab-exp-support.tex
\begin{table}[t]
\centering
\footnotesize
\caption{What each mechanism retains after a change. ``W'': weight;
        ``S'': state plane, including weight and KV; ``E'': execution plane.
        ``H'': host-side prologue.}
\label{tab:eval-support}
\resizebox{\columnwidth}{!}{%
\begin{tabular}{llll}
\hline
Scenario & Anchor & Dynamo & \sys \\
\hline
Same configuration & S & W+E & All \\
Weight upgrade & None & None & H + E \\
Capacity change & W & W & All \\
Ladder shrink & W & W & All (reuses graph subset) \\
Ladder growth & W & W & All except graph family \\
Backend change & W & W & S + Unaffected units \\
Layout change & None & None & Compiled cache \\
\hline
\end{tabular}%
}

\end{table}

%% file: tex/fig-exp-e2e-ttft.tex
\begin{figure*}[t]
\centering
\includegraphics[width=\textwidth]{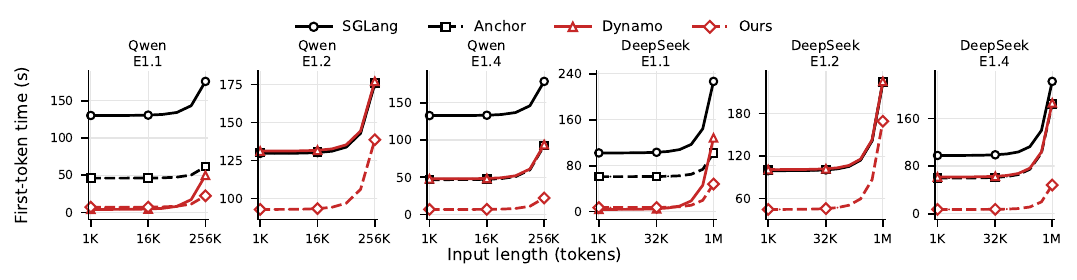}

\caption{Post-fault first-token time versus input length for E1.1, E1.2, and E1.4.}

\label{fig:eval-e2e-ttft}
\end{figure*}

%% file: tex/tab-exp-capacity.tex
\begin{table}[t]
\centering
\small
\caption{KV-pool initialization time (s). Values in
parentheses are the \texttt{mem-fraction-static} argument in SGLang.}
\label{tab:eval-capacity}
\resizebox{0.8\columnwidth}{!}{%
\begin{tabular}{lrrr}
\hline
Model & Cold (0.8) & Hot (0.7) & Hot (0.9) \\
\hline
Qwen & 0.43 & 0.07 & 0.06 \\
DeepSeek & 0.16 & 0.03 & 0.03 \\
\hline
\end{tabular}%
}

\end{table}

%% file: tex/tab-exp-cg.tex
\begin{table}[t]
\centering
\footnotesize

\caption{Graph reuse results (batch sizes $2,4,\dots,512$).}
\label{tab:eval-cg}
\resizebox{0.9\columnwidth}{!}{%
\begin{tabular}{lrrrr}
\hline
 & \multicolumn{2}{c}{Qwen} & \multicolumn{2}{c}{DeepSeek} \\
\cmidrule(lr){2-3}\cmidrule(lr){4-5}
Level & Time (s) & vs.\ L4 & Time (s) & vs.\ L4 \\
\hline
L1 & 0.5 & $-99.8$\% & 0.8 & $-99.6$\% \\
L2 & 8.8 & $-96.4$\% & 6.5 & $-97.3$\% \\
L3 & 7.3 & $-97.0$\% & 5.3 & $-97.8$\% \\
L4 & 242.8 & -- & 238.0 & -- \\
\hline
\end{tabular}%
}

\end{table}

%% file: tex/fig-exp-ipc.tex
\begin{figure}[t]
    \centering
    \includegraphics[width=0.95\linewidth]{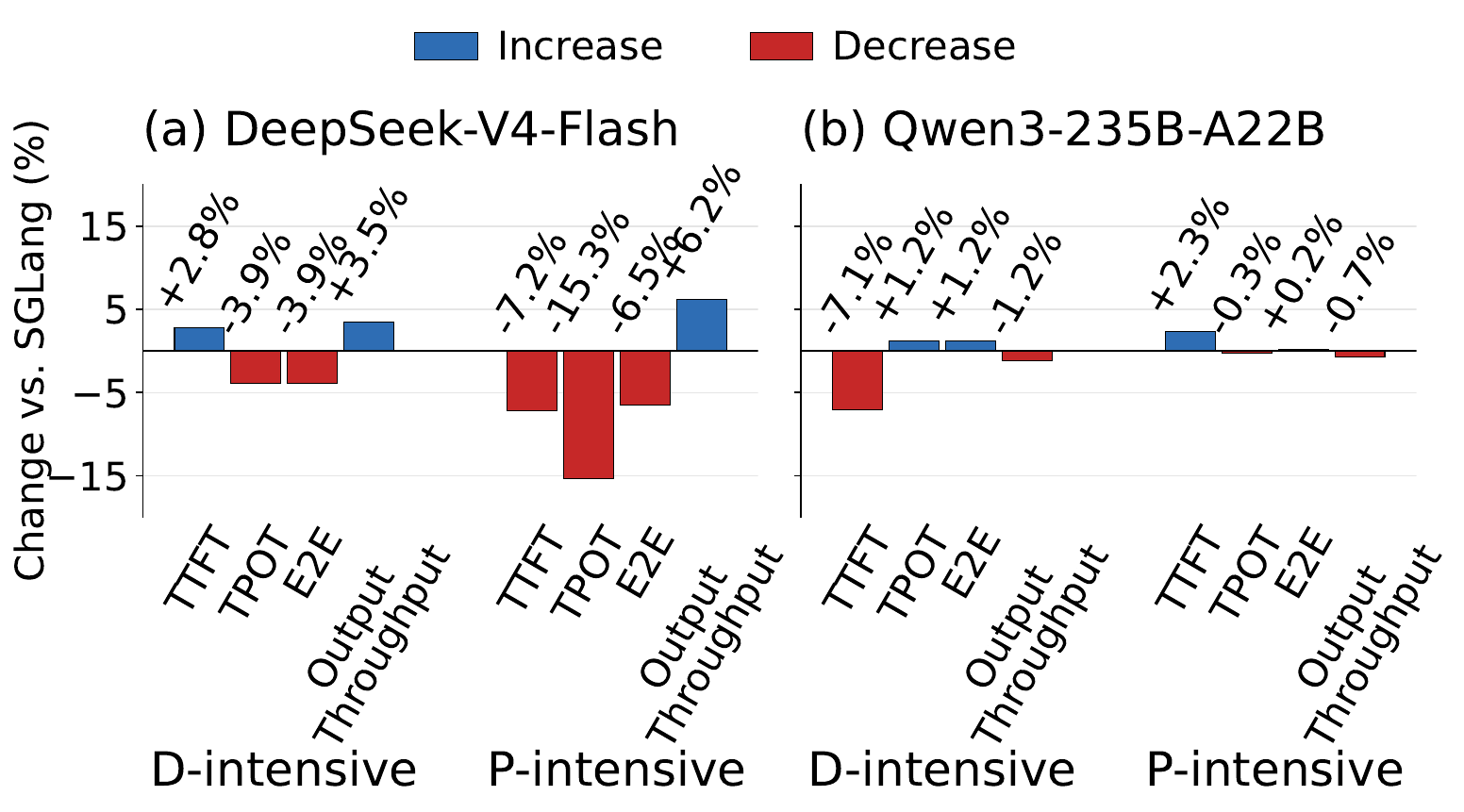}
    
    \caption{Serving performance of \sys.}
    
    \label{fig:eval-ipc}
\end{figure}

%% file: tex/tab-exp-ipc-micro.tex
\begin{table}[t]
\centering
\small
\caption{Mean client-visible cost ($\mu$s/op) on one H100.}
\label{tab:eval-ipc-micro}
\resizebox{\columnwidth}{!}{%
\begin{tabular}{lrrr}
\hline
Pattern & Native & Forwarded & Change \\
\hline
Kernel launch (empty) & 1.6 & 0.1 & $-93.8$\% \\
Kernel launch (16 args) & 1.7 & 0.1 & $-94.1$\% \\
Launch + event sync / 64 & 1.8 & 0.2 & $-88.9$\% \\
Launch + stream sync (RTT) & 6.7 & 2.7 & $-59.7$\% \\
Event query (completed) & 1.2 & 0.2 & $-83.3$\% \\
16\,KiB H2D copy & 2.6 & -- & -- \\
\hline
\end{tabular}%
}

\end{table}

%% file: tex/fig-exp-ngram.tex
\begin{figure}[t]
    \centering
    \includegraphics[width=0.95\linewidth]{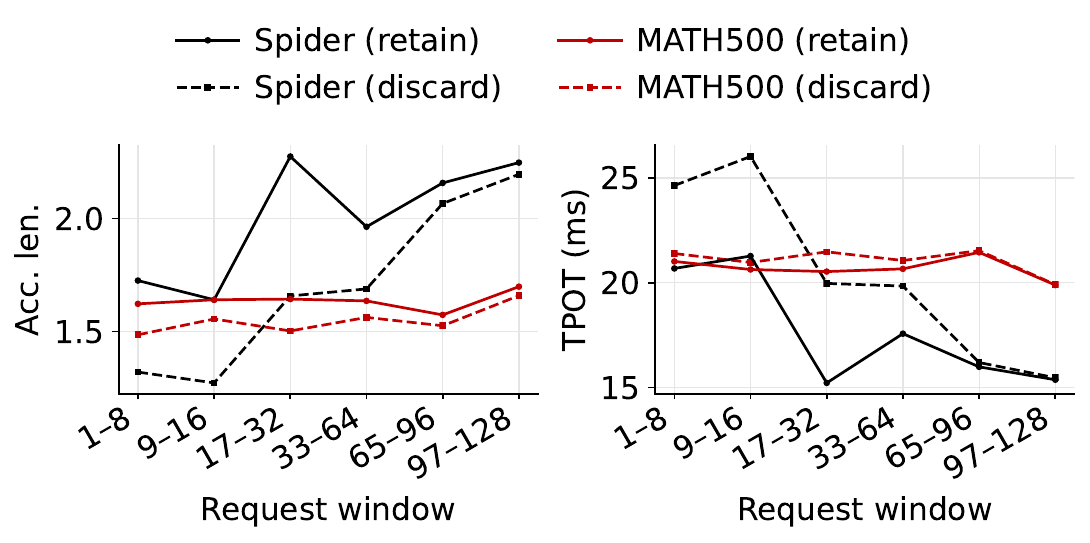}
    
    \caption{N-gram reuse results.}
    
    \label{fig:eval-ngram}
\end{figure}

%% file: tex/09_related.tex
\section{Related Work}
\label{sec:related}

\textbf{LLM inference engines.} Modern engines~\cite{Orca,vLLM,SGLang}
involves many inference optimizations, such as
continuous batching~\cite{Orca,vLLM}, paged and radix-based KV
management~\cite{vLLM,SGLang}, chunked prefill~\cite{SarathiServe},
speculative decoding~\cite{SpecInfer,EAGLE}, and prefill-decode
disaggregation~\cite{DistServe,Splitwise,Mooncake}. These optimizations are
configuration-specific, so a restart reconstructs the whole engine.
Although there are many startup optimization efforts, such as fast
loaders~\cite{flashboot,InstantTensor,ServerlessLLM,BlitzScale}, graph
materialization~\cite{Foundry,Medusa}, overlapping
initialization~\cite{IgniteServe,InstantInfer,HydraServe}, and
pre-warming~\cite{WarmServe,DeepServe}, the resources remain bound to a
process and a configuration, and these techniques do not decide which
resources can survive a change. \sys instead interposes at the libraries
boundary and retains what the engine built, preserving the engine's own
optimizations.

\textbf{Resource disaggregation.} Resource disaggregation separates ownership
from use, allowing resources to be reused and to survive a consumer's
failure. Prior systems disaggregate memory~\cite{Farm,Pond,TPP,AIFM}, GPU
access~\cite{MPS,MIG,rCUDA,Gavel,AntMan,Torpor}, process
state~\cite{CRIU,cuda-checkpoint,Singularity,PhOS,GCR}, and 
data~\cite{Anchor,Dynamo,vAttention,GMLake}. The resources they disaggregate
are plain memory, whole process images, or complete engine snapshots. An
engine's execution resources are live objects with process-local handles; they
cannot be mapped like data. \sys extends disaggregation to this plane: a
residency server owns the execution resources, and successive engines attach
through proxy handles.

\textbf{Cache systems and reuse.} Caching reuses work across requests,
instances, or restarts. LLM serving caches KV
blocks~\cite{vLLM,SGLang,CachedAttention,CacheBlend,Mooncake},
weights~\cite{ServerlessLLM,BlitzScale,InstantTensor,flashboot}, compiled
artifacts and graph templates~\cite{Triton,FlashInfer,Foundry,Medusa}, and
whole snapshots or warm pools~\cite{WarmServe,DeepServe,Dynamo}. These caches
assume an object is immutable, such as a compiled binary, or valid for an
entire request or instance, such as a KV block or snapshot, and their
identities are coarse. In contrast, \sys caches at per-resource
granularity: each resident unit has its own identity, and
the server validates, reuse, repairs, or rebuilds it.


%% file: tex/10_discussion.tex
\section{Discussion}
\label{sec:discussion}

\textbf{Compatibility.} \sys uses unmodified upstream engines and preserves
their serving path through injected Python hooks. 
These hooks depend on engine internals such as initialization order, 
so each supported upstream release needs integration test, and internal changes
require hook updates. Although our evaluation focus on SGLang,
the design is compatible with other frameworks such as vLLM.

\textbf{Extensibility.} Our evaluation covers the reconfiguration dimensions
that dominate restarts, including the CUDA graph ladder, the GPU memory fraction, and
memory layout. Since the space of possible reconfigurations is not enumerable,
other settings and combinations remain uncharacterized. Covering a new configuration mainly
requires declaring its dependencies and validating reuse under it.

\textbf{Correctness.} \sys checks resource identities and dependencies before
reuse. We validate these checks with inference results comparisons and targeted fault
tests. A resource that
fails a check, or whose reuse cannot be validated, is rebuilt rather than
silently reused.

\textbf{Parallelism change.} \sys rebuilds the KV cache even
when only the parallelism of MoE layers change, although the
attention layout is unchanged and the cached KV pages remain valid. Existing
work transforms weight layouts within an engine~\cite{flashboot}, making it possible to keep the KV cache and to convert weights in place instead of reloading them. We leave this as future work.

\input{tex/tab-exp-pd}

%% file: tex/tab-exp-pd.tex
\begin{table}[t]
\centering
\footnotesize
\caption{PD restart time (s). P: prefill; D: decode.}
\label{tab:eval-pd}
\resizebox{0.7\columnwidth}{!}{%
\begin{tabular}{llrr}
\hline
Model & Side & SGLang & \sys{} \\
\hline
DeepSeek & P & 82.2 & 13.5 \\
DeepSeek & D & 82.0 & 12.8 \\
Qwen & P & 62.1 & 13.1 \\
Qwen & D & 66.2 & 11.5 \\
\hline
\end{tabular}%
}

\end{table}

%% file: tex/11_conclusion.tex
\section{Conclusion}
\label{sec:conclusion}

To accelerate LLM engine restart under reconfiguration scenarios, we present \sys, a layered
residency system that decouples resource ownership from the engine process.
\sys accelerates restart through fine-grained resource management across engine generation 
and ahead-of-time initialization. Across reconfiguration scenarios, \sys
restarts engines up to 7.1-8.3$\times$ faster than the state-of-the-art methods, 
returns the first token up to 6.8--8.3$\times$ sooner.